\documentclass{article}

\usepackage{PRIMEarxiv}

\usepackage{amsmath,amssymb,amsthm,mathtools}
\usepackage{graphicx}
\usepackage{booktabs}
\usepackage{enumitem}
\usepackage[dvipsnames]{xcolor}
\usepackage{microtype}
\usepackage{hyperref}
\usepackage{authblk}

\numberwithin{equation}{subsection}
\theoremstyle{plain}
\newtheorem{theorem}{Theorem}[subsection]

\newtheorem{proposition}[theorem]{Proposition}
\newtheorem{corollary}[theorem]{Corollary}
\newtheorem{conjecture}[theorem]{Conjecture}

\theoremstyle{definition}

\theoremstyle{remark}

\newcommand{\ket}[1]{\lvert #1\rangle}

\newcommand{\sgn}{\operatorname{sgn}}

\title{Preparation of $L$-qubit TFIM ground states \\ can be done in $L/2$ layers of VQCS}

\author[1]{Edward Jiang\thanks{ye-duo.jiang@icfo.eu}\,\,\,}

\affil[1]{ICFO -- Institut de Ciencies Fotoniques, The Barcelona Institute of Science and Technology \newline 08860 Castelldefels, Barcelona, Spain}

\begin{document}
\maketitle

\begin{abstract}
We show that the ground state of a transverse-field Ising model (TFIM) on even $L$ qubits and arbitrary field strength can always be prepared by a variational quantum-classical simulation (VQCS) circuit ansatz containing $L/2$ layers, thus proving the weak form of a conjecture originally posed by Ho and Hsieh. The strong form of the conjecture regarding the saturation of the expressivity of the ansatz at $L/2$ layers was recently disproved. Our proof uses recent techniques in quantum signal processing (QSP) to reduce the problem to the existence of two polynomials satisfying certain conditions, which we then explicitly construct. Consequently, the rotation angles can be found numerically without simulating the quantum circuit.
\end{abstract}

\section{Introduction}\label{sec:intro}

The variational quantum-classical simulation (VQCS) ansatz is a variational ansatz originally used to prepare ground states of the transverse-field Ising model (TFIM), inspired by the quantum approximate optimization algorithm (QAOA) \cite{farhi2014quantum,farhi2016quantum} and variational quantum eigensolvers (VQE) \cite{peruzzo2014variational,wecker2015progress}. Letting $X_j,Y_j,Z_j$ denote the Pauli operators on site $j$, the ansatz on $L$ qubits consists of alternating layers between the two Hamiltonians
\begin{align}
H_X&=-\sum_{j=1}^LX_j\qquad\qquad\qquad
H_{ZZ}=-\sum_{j=1}^L Z_jZ_{j+1}
\end{align}
so that, for a circuit with $p$ layers, parameter vectors $\vec\gamma=(\gamma_1,\cdots,\gamma_p)$ and $\vec\beta=(\beta_1,\cdots,\beta_p)$, and initial state $\ket{\Psi_0}=\ket{{+}}^{\otimes L}$ which is the ground state of $H_X$, the final state is given by
\begin{align}
\ket{\Psi;p,\vec\gamma,\vec\beta}=\left(\prod_{k=1}^p\exp\left(-i\beta_kH_X\right)\exp\left(-i\gamma_kH_{ZZ}\right)\right)\ket{\Psi_0}
\end{align}
The primary aim is to variationally prepare ground states of the TFIM with periodic boundaries, which has the Hamiltonian $H(g)=H_{ZZ}+gH_X$ for any chosen $g\in\mathbb{R}$. 

The authors of \cite{ho2019efficient} presented the following conjectures on the expressivity of VQCS:
\begin{conjecture}[Strong form]\label{conj:strong}
For even $L$, any state that can be prepared by a VQCS circuit with $p\geq 1$ layers and parameters $(\vec{\gamma}, \vec\beta)$ can also be prepared by a VQCS circuit with $L/2$ layers and other parameters $(\vec\gamma ',\vec\beta')$.
\end{conjecture}
\begin{conjecture}[Weak form]\label{conj:weak}
For even $L$ and any field strength $g$, the ground state of the TFIM can be prepared by a VQCS circuit with $L/2$ layers.
\end{conjecture}
The strong form has recently been proven to be false \cite{jiang2026counterexample} using an explicit 4-qubit counterexample. It is sufficient but not necessary for the weak form of the conjecture to hold. (Indeed, the weak form follows from the strong form by Trotterizing the evolution of a quantum adiabatic algorithm \cite{farhi2001quantum,farhi2000quantum}, which prepares the exact ground state as $p\to\infty$, then utilizing compactness of the parameter manifold.) Evidence for the weak form has been established in the literature both analytically using the free-fermion solution \cite{dreyer2021quantum} and also numerically \cite{arezzo2026digital,ho2019efficient,matos2023characterization}. More recently, techniques from quantum signal processing were used to prove the related Farhi-Goldstone-Gutmann conjecture \cite{farhi2014quantum} concerning the case where $p<L/2$ \cite{kol2026machine,marwaha2026qaoa}. 

In this paper we prove the weak form, Conjecture \ref{conj:weak}. Our proof consists of two main steps. First, following the techniques developed in \cite{kol2026machine,marwaha2026qaoa}, we map the VQCS circuit to a quantum signal processing (QSP) sequence, which reduces the problem to the existence of polynomials satisfying a certain set of conditions. Second, we explicitly construct such polynomials based on a Fej\'er-Riesz factorization on the real line.

\section{Main result}

\subsection{Reduction to polynomial formulation}

Fix an even $L\geq 2$ and let $p=L/2$. We first move to the free-fermion pseudospin picture \cite{mbeng2020quantum,wang2018quantum} via a unitary transformation $V$ of the even-parity subspace invariant under $H_X$ and $H_{ZZ}$.
\begin{proposition}\label{prop:free_fermions}
Let $\mathcal{H}\subset\mathbb{C}^{2^L}$ be the (smallest) subspace containing $\ket{\Psi_0}$ that is invariant under $H_X$ and $H_{ZZ}$. Let $k_j=(2j-1)\pi/L$ for $1\leq j\leq p$. Then there exists a unitary transformation $V:\mathcal{H}\to \mathbb{C}^{2^p}$ such that $V\ket{\Psi_0}=\ket{0}^{\otimes p}$ and
\begin{align}
VH_XV^\dagger&=-2\sum_{j=1}^p Z_j \qquad\qquad VH_{ZZ}V^\dagger =-2\sum_{j=1}^p\left(\sin k_j\cdot X_j+\cos k_j\cdot Z_j\right)
\end{align}
\end{proposition}
\begin{proof}
The map $V$ was constructed explicitly in \cite{wang2018quantum}, section IV. B, with the opposite sign convention. The initial state is the ground state of $VH_XV^\dagger$.
\end{proof}
\begin{corollary}\label{coro:ground_state}
The ground state of $VH(g)V^\dagger$ is the product state where the state $\ket{n_j}$ of each pseudospin $j$ is
\begin{align}
\ket{n_j}=\frac{1}{\mathcal{N}}\left(\left(g+\cos k_j+\sqrt{1+g^2+2g\cos k_j}\right)\ket{0}+\sin k_j\ket{1}\right)\label{eq:local_ground_state}
\end{align}
for some normalization constant $\mathcal{N}$.
\end{corollary}
\begin{proof}
The single-site Hamiltonian of each pseudospin $j$ is $-2\sin k_j\cdot X_j - 2(g+\cos k_j)\cdot Z_j$, which has the ground state $\ket{n_j}$ given by (\ref{eq:local_ground_state}).
\end{proof}
If $g\neq 0$, the global ground state of $H(g)$ is unique and lies in $\mathcal{H}$ \cite{damski2014exact,mbeng2020quantum}. If $g=0$, the ground state in the even-parity subspace is the GHZ state. Thus at this point we exclusively work in this picture. 

Let $R_{\hat n}(\alpha)$ denote a single-qubit rotation by angle $\alpha$ around axis $\hat n$, and let $b_j=(\sin k_j,0,\cos k_j)$. By Proposition \ref{prop:free_fermions}, the final state of the VQCS circuit given parameters $(\vec{\gamma},\vec{\beta})$ is (up to a global phase) the product state
\begin{align}
\ket{\tilde{\Psi};p,\vec\gamma,\vec\beta}&=V\ket{\Psi;p,\vec\gamma,\vec\beta}=\bigotimes_{j=1}^p\left(\prod_{\ell=1}^p R_z(-4\beta_\ell)R_{b_j}(-4\gamma_\ell)\right)\ket{0}\label{eq:vqcs_state}
\end{align}
For $a\in[-1,1]$, let $W(a)=R_x(-2\arccos a)$. We rewrite the above in the form of quantum signal processing (QSP) ~\cite{gilyen2019quantum,low2017optimal,low2016methodology}.
\begin{proposition}\label{prop:vqcs_state}
For all $1\leq j\leq p$, the final state of pseudospin $j$ can be written as
\begin{align}
\ket{\tilde{\Psi}_j}=U_{\vec{\phi}}(k_j)\ket{0}=R_z(\phi_{0})\left(\prod_{\ell=1}^{2p}W(\cos (k_j/2))R_z(\phi_\ell)\right)\ket{0}
\end{align}
for some fixed vector of angles $\vec{\phi}=(\phi_0,\phi_1,\cdots,\phi_{2p})$ dependent on $\vec{\gamma},\vec{\beta}$.
\end{proposition}
\begin{proof}
The result follows from (\ref{eq:vqcs_state}) after writing 
\begin{align}
R_{b_j}(-4\gamma_\ell)=R_z(-\pi/2)W(\cos(k_j/2))R_z(\pi-4\gamma_\ell)W(\cos(k_j/2))R_z(-\pi/2)
\end{align}
and fusing adjacent $Z$ rotations.
\end{proof}

\begin{proposition}\label{prop:vqcs_qsp}
Suppose that $\mathcal{P},\mathcal{Q}\in\mathbb{C}[x]$ with $\text{deg}\,\mathcal{P}\leq p$, $\text{deg}\,\mathcal{Q}\leq p-1$, and $|\mathcal{P}(x)|^2+(1-x^2)|\mathcal{Q}(x)|^2=1$ for all $x\in [-1, 1]$. Then there exists $\vec{\phi}\in\mathbb{R}^{2p+1}$ such that, for all $k\in[0,\pi]$,
\begin{align}
U_{\vec{\phi}}(k)\ket{0}=\mathcal{P}(\cos k)\ket{0}+\sin k\,\mathcal{Q}(\cos k)\ket{1}
\end{align}
\end{proposition}
\begin{proof}
Given $\mathcal{P},\mathcal{Q}$, define the polynomials $P(a)=\mathcal{P}(2a^2-1)$ and $Q(a)=2ia\overline{\mathcal{Q}}(2a^2-1)$. Then $P$ is even and $\text{deg}\,P\leq 2p$, $Q$ is odd and $\text{deg}\,Q\leq 2p-1$, and $|{P}(a)|^2+(1-a^2)|{Q}(a)|^2=1$ for all $|a|\leq 1$ since $|2a^2-1|\leq 1$. The result follows from the QSP theorem \cite{gilyen2019quantum} using $a=\cos(k/2)$.
\end{proof}

\begin{proposition}\label{prop:poly_cond}
For $1\leq j\leq p$ and arbitrary $g\in\mathbb{R}$, let $x_j=\cos k_j$ and $r_j=\sqrt{1+g^2+2gx_j}$. If there exist polynomials $\mathcal{P},\mathcal{Q}\in\mathbb{C}[x]$ with $\text{deg}\,\mathcal{P}\leq p$, $\text{deg}\,\mathcal{Q}\leq p-1$, and $|\mathcal{P}(x)|^2+(1-x^2)|\mathcal{Q}(x)|^2=1$ for all $x\in [-1, 1]$, and such that $\mathcal{P}(x_j)=(g+x_j+r_j)\mathcal{Q}(x_j)$ for all $1\leq j\leq p$, then there exists a VQCS circuit with parameters $\vec\gamma,\vec\beta$ that produces the ground state of $H(g)$.
\end{proposition}
\begin{proof}
For such $\mathcal{P},\mathcal{Q}$, we have by Proposition \ref{prop:vqcs_qsp} that there exists $\vec{\phi}\in\mathbb{R}^{2p+1}$ such that
\begin{align}
U_{\vec{\phi}}(k_j)\ket{0}&=\mathcal{P}(x_j)\ket{0}+\sin k_j\,\mathcal{Q}(x_j)\ket{1}\\
&=(g+x_j+r_j)\mathcal{Q}(x_j)\ket{0}+\sin k_j\,\mathcal{Q}(x_j)\ket{1}
\end{align}
for all $1\leq j\leq p$. By Proposition \ref{prop:vqcs_state}, there exists a VQCS circuit with parameters $\vec\gamma,\vec\beta$ that prepares each pseudospin $j$ in this state (since $(\vec\gamma,\vec\beta)$ can be reconstructed from $\vec\phi$). By Corollary \ref{coro:ground_state}, this state is the ground state of $H(g)$.
\end{proof}

\subsection{Explicit construction}

We now aim to construct polynomials which satisfy the conditions in Proposition \ref{prop:poly_cond}. For $1\leq j\leq p$, let $x_j=\cos k_j$, and let $r(x)=\sqrt{1+g^2+2gx}$ and $r_j=r(x_j)$ as in Proposition \ref{prop:poly_cond}. Let $0\neq g\in\mathbb{R}$ and define the function $c_g:(-1,1)\to\mathbb{R}$ as
\begin{align}
c_g(x)=\frac{1}{g+x+r(x)}
\end{align}
Let $F_g\in\mathbb{R}[x]$ be the polynomial of degree at most $2p-1$ whose values and first derivatives matches those of $c_g$ at each point $x_j$, for $1\leq j\leq p$. Such a polynomial exists and is unique by Hermite interpolation \cite{trefethen2019approximation}. Define a new polynomial $\Omega_g\in \mathbb{R}[s]$ as
\begin{align}
\Omega_g(s)=1-\left(s+\frac{s^2-1+g^2}{2g}\right)F_g\left(\frac{s^2-1-g^2}{2g}\right)\label{eq:omega_def}
\end{align}
Note that $\text{deg}\,\Omega_g\leq 4p$.

\begin{proposition}\label{prop:easy_conds}
For every $0\neq g\in\mathbb{R}$ and $s\in\mathbb{R}$, $\Omega_g$ satisfies
\begin{align}
\Omega_g(s)\frac{1-(s-g)^2}{2g}-\Omega_g(-s)\frac{1-(s+g)^2}{2g}=2s\label{eq:omega_unitarity}
\end{align}
Furthermore, $r_j$ is a root of $\Omega_g(s)$ for all $1\leq j\leq p$.
\end{proposition}
\begin{proof}
Equation (\ref{eq:omega_unitarity}) follows via direct substitution into (\ref{eq:omega_def}). Also, $\Omega_g(r_j)=0$ since $F_g(x_j)=c_g(x_j)=\frac{1}{g+x_j+r_j}$ by construction.
\end{proof}

\begin{proposition}\label{prop:positivity}
For every $0\neq g\in\mathbb{R}$ and $s\in\mathbb{R}$, $\Omega_g(s)\geq 0$.
\end{proposition}
This proposition allows a Fej\'er-Riesz-style factorization of $\Omega_g(s)$, i.e. a decomposition of the form $\Omega_g(s)=|\omega(s)|^2$ for some complex polynomial $\omega(s)$. The proof is technical and so is given in Appendix \ref{app:proof}.






\begin{proposition}\label{prop:explicit_form}
For every $g\neq 0$, there exist polynomials $\mathcal{P},\mathcal{Q}\in\mathbb{C}[x]$ that satisfy the assumptions in Proposition \ref{prop:poly_cond}.
\end{proposition}
\begin{proof}
By Proposition \ref{prop:positivity}, there exists $\omega\in\mathbb{C}[s]$ with $\text{deg}\,\omega\leq 2p$ such that $|\omega(s)|^2=\Omega_g(s)$. Write $\omega(s)=\omega_0(s^2)+s\,\omega_1(s^2)$ with $\omega_0,\omega_1\in\mathbb{C}[s]$, and define
\begin{align}
\mathcal{P}(x)&=\omega_0(r(x)^2)-(g+x)\omega_1(r(x)^2)\qquad\qquad \mathcal{Q}(x)=-\omega_1(r(x)^2)
\end{align}
Note that $\text{deg}\,\mathcal{P}\leq p$ and $\text{deg}\,\mathcal{Q}\leq p-1$ since $\text{deg}\,\omega_0\leq p$ and $\text{deg}\,\omega_1\leq p-1$. By Proposition \ref{prop:easy_conds}, for any $x\in[-1, 1]$, we have by continuity that
\begin{align}
|\mathcal{P}(x)|^2+(1-x^2)|\mathcal{Q}(x)|^2&=\frac{\Omega_g(r(x))\frac{1-(r(x)-g)^2}{2g}-\Omega_g(-r(x))\frac{1-(r(x)+g)^2}{2g}}{2r(x)}=1
\end{align}
Lastly, by Proposition \ref{prop:easy_conds}, each $r_j$ is a real root of $\Omega_g(s)$, with multiplicity at least 2 since $\Omega_g\geq 0$ in a neighbourhood of $r_j$, so they are also roots of $\omega(s)$. Thus
\begin{align}
\mathcal{P}(x_j)-(g+x_j+r_j)\mathcal{Q}(x_j)=\omega(r_j)=0
\end{align}
\end{proof}

\begin{proposition}
Conjecture \ref{conj:weak} holds for all even $L\geq 2$ and $g\in\mathbb{R}$.
\end{proposition}
\begin{proof}
Let $g\in\mathbb{R}$. If $g=0$ the result follows from \cite{mbeng2019quantum}, section IV. B. If $g\neq 0$ the result follows from Propositions \ref{prop:poly_cond} and \ref{prop:explicit_form}.
\end{proof}

\section{Conclusion}

In this paper, we showed that the ground state of a transverse-field Ising model on $L$ qubits, where $L$ is even, and arbitrary field strength can always be prepared by a VQCS circuit containing $L/2$ layers. This proves the weak form of the conjecture by Ho and Hsieh (\ref{conj:weak}), while the strong form of the conjecture (\ref{conj:strong}) was already shown to be false \cite{jiang2026counterexample}. Furthermore, the proof is constructive, so the variational parameters can be found by following the process described here without needing to simulate the quantum circuit.

\bibliographystyle{plain}
\bibliography{references}

\newpage

\appendix

\section{Proof of Proposition \ref{prop:positivity}} \label{app:proof}

Let $T_p$ denote the degree-$p$ Chebyshev polynomial. Let $0\neq g\in\mathbb{R}$, let $D_g=\{x\in\mathbb{R}\,:\,1+g^2+2gx\geq 0\}$ be the domain where $r(x)$ is defined, let $\Gamma_g=\mathbb{R}\backslash D_g$, let $D_g^\circ$ be the interior of $D_g$, and $\overline{\Gamma}_g$ the closure of $\Gamma_g$. Note that $D_g$ is a closed half-line with one endpoint at $-(1+g^2)/2g$ and the other at $\infty$ if $g>0$ and $-\infty$ if $g<0$. In particular, $[-1,1]\subseteq D_g$. Lastly, let $I_g=\{x\in D_g^\circ\,:\,g+x+r(x)>0\}$ and note that $(-1,1)\subseteq I_g$.

We extend $r(x)$ and $c_g(x)$ to the complex plane using the principal branch of the square root, so that $r(z)$ is analytic on $\mathbb{C}\backslash\overline{\Gamma}_g$ and positive on $D_g^\circ$, and $c_g(z)$ is analytic on $\mathbb{C}\backslash\left(\overline{\Gamma}_g\cup\{\pm 1\}\right)$.

\begin{proposition}\label{prop:c_contour_rep}
Define the function $\rho_g:\Gamma_g\to\mathbb{R}$ as
\begin{align}
\rho_g(t)=\frac{\sgn(g)\sqrt{-\left(1+g^2+2gt\right)}}{\pi(t^2-1)}
\end{align}
\end{proposition}
and let $m_-=\max(1-g,0)$ and $m_+=\min(1+g,0)$. Then for all $x\in D_g^\circ\backslash\{\pm 1\}$,
\begin{align}
c_g(x)&=\frac{m_-}{x+1}+\frac{m_+}{x-1}+\int_{\Gamma_g}\frac{\rho_g(t)}{x-t}\,dt
\end{align}
\begin{proof}
We have that $c_g(z)=O(1/z)$ as $|z|\to\infty$ and the residues of $c_g$ are $m_-$ at $-1$ and $m_+$ at ${+}1$ (if $m_\pm=0$, the corresponding singularity is integrable). Also, on the branch cut $\overline{\Gamma}_g$, the boundary values $r(t\pm i0)=\pm i\sgn(g)\sqrt{-(1+g^2+2gt)}$ produce $c_g(t-i0)-c_g(t+i0)=2\pi i\rho_g(t)$. Consider a contour $\mathcal{C}$ that encloses $x$ and $x_j$ for $1\leq j\leq p$, and is deformed around $\pm 1$ and $\Gamma_g$. The result follows from applying Cauchy's integral formula to $c_g$.
\end{proof}

\begin{proposition}\label{prop:interp_error}
Recall that $F_g(x)$ is the Hermite interpolant of $c_g(x)$ at the Chebyshev nodes $x_j$, $1\leq j\leq p$. Then the interpolation error can be written as
\begin{align}
c_g(x)-F_g(x)=T_p(x)^2\left(\frac{m_-}{x+1}+\frac{m_+}{x-1}+\int_{\Gamma_g}\frac{\rho_g(t)}{T_p(t)^2(x-t)}\,dt\right)
\end{align}
\end{proposition}
\begin{proof}
For $x\in D_g^\circ\backslash\{\pm 1\}$ and the same contour $\mathcal{C}$ as Proposition \ref{prop:c_contour_rep}, we have by \cite[Ch. 11]{trefethen2019approximation} that
\begin{align}
c_g(x)-F_g(x)=\frac{1}{2\pi i}\oint_\mathcal{C}\frac{T_p(x)^2}{T_p(t)^2}\frac{c_g(t)}{t-x}\,dt
\end{align}
The result follows from the residue theorem, using Proposition \ref{prop:c_contour_rep} and $T_p(\pm 1)^2=1$.
\end{proof}

\begin{proposition}\label{prop:signs}
For $x\in D_g^\circ\backslash\{\pm 1\}$, let
\begin{align}
K_g(x)=\int_{\Gamma_g}\frac{\rho_g(t)\left(1-T_p(t)^{-2}\right)}{x-t}\,dt
\end{align}
Then $K_g\geq 0$ on $D_g^\circ$, and $c_g-K_g>0$ on $I_g\backslash\{\pm 1\}$.
\end{proposition}
\begin{proof}
For the first inequality, $\Gamma_g\cap [-1,1]=\O$ implies that $T_p(t)^2> 1$ on $\Gamma_g$, and the result follows since $\rho_g(t)$ and $x-t$ have the same sign.

For the second inequality, Proposition \ref{prop:c_contour_rep} gives
\begin{align}
c_g(x)-K_g(x)=\frac{m_-}{x+1}+\frac{m_+}{x-1}+\int_{\Gamma_g}\frac{\rho_g(t)}{T_p(t)^2(x-t)}\,dt
\end{align}
The integral is positive since $\rho_g(t)$ and $x-t$ have the same sign. For the first term, $m_-\neq 0$ implies that $g<1$, so $I_g\subseteq(-1,\infty)$ and thus $m_-/(x+1)\geq 0$ on $I_g\backslash\{-1\}$. For the second term, $m_+\neq 0$ implies that $g<-1$, so $I_g\subseteq(-\infty, 1)$ and thus $m_+/(x-1)\geq 0$ on $I_g\backslash\{1\}$.
\end{proof}

\begin{proof}[Proof of Proposition \ref{prop:positivity}]
Since $\Omega_g$ is a polynomial, it suffices to take $s\notin\{0,\pm|1-g|,\pm|1+g|\}$. For such $s$, let $\sigma=|s|$ and $\chi=(s^2-1-g^2)/2g$, then $\chi\in D_g^\circ\backslash\{\pm 1\}$ and so $g+\chi+r(\chi)\neq 0$. By Proposition \ref{prop:interp_error}, we have
\begin{align}
\Omega_g(s)&=\left(1-T_p(\chi)^2\right)\left(1-\left(g+\chi+s\right)c_g(\chi)\right)+T_p(\chi)^2\left(1-(g+\chi+s)K_g(\chi)\right)
\end{align}
We split into two cases:
\begin{enumerate}
\item $s>0$: In this case, $c_g(\chi)=1/(g+\chi+s)$, and so
\begin{align}
\Omega_g(s)=T_p(\chi)^2\left(1-K_g(\chi)/c_g(\chi)\right)
\end{align}
If $c_g(\chi)<0$ then $K_g(\chi)\geq 0$ by Proposition \ref{prop:signs}, and if $c_g(\chi)>0$, then $\chi\in I_g$, and so $K_g(\chi)/c_g(\chi)<1$ by Proposition \ref{prop:signs}. Thus $\Omega_g(s)\geq 0$.

\item $s<0$: In this case, $1-(g+\chi+s)c_g(\chi)=-2sc_g(\chi)$, and so
\begin{align}
\Omega_g(s)&=-2s\left(1-T_p(\chi)^2\right)c_g(\chi)+T_p(\chi)^2\left(1-(g+\chi+s)K_g(\chi)\right)
\end{align}
If $g+\chi+s<0$, then $K_g(\chi)\geq 0$ by Proposition \ref{prop:signs}, and $c_g(\chi)$ and $1-T_p(\chi)^2$ both have the same sign as $1-\chi^2$ (or is 0). If $g+\chi+s>0$, then $\chi\in I_g$ implies that $c_g(\chi)> K_g(\chi)$ by Proposition \ref{prop:signs}, and so $\Omega_g(s)=-2sc_g(\chi)+T_p(\chi)^2(g+\chi+s)(c_g(\chi)-K_g(\chi))>0$. In any case, $\Omega_g(s)\geq 0$.
\end{enumerate}
\end{proof}

\end{document}